# Context, Not Craft: Situational Context Outweighs Prompting Techniques in LLM Decision Support

Jonathan Kuzmanko

## Author Note

Jonathan Kuzmanko

https://orcid.org/0009-0007-2137-0253

Email: kuzj01@vse.cz

# Abstract

Can better prompts compensate for missing information when managers consult large language models (LLMs) on decisions? Prompting advice has shifted toward context engineering, yet the relative weight of situational information, prompting techniques and model choice remains unclear for decisions without a single objectively correct answer. In a fully crossed experiment, three frontier LLMs (April 2026 versions) answered 20 expert-validated operational decision scenarios under three role framings, two levels of situational context and three prompting techniques. The 1,080 recommendations were coded for decision-process quality (PrOACT, 0–5), blind to model and technique, with 25% independently double-coded. Differences between scenarios accounted for more variance (28%) than all prompt and model choices combined (17%). About 95 added words of situational detail raised quality by 0.77 points, compared with 0.44 for a chain-of-thought instruction (difference 0.33, 95% CI [0.14, 0.52]), and improved the mean in 19 of 20 scenarios. A rich brief with a plain instruction outscored a basic brief with step-by-step reasoning (3.09 vs. 2.79). The context effect kept 92% of its size after adjustment for response length, whereas the difference between the two highest-scoring models became nonsignificant. Role framing and single-pass self-refinement produced no average gain. Selecting and communicating decision-specific information appears to be a central managerial contribution to LLM decision support.

# Context, Not Craft: Situational Context Outweighs Prompting Techniques in LLM Decision Support

For several years, research on prompting large language models (LLMs) concentrated on how to write the request. Chain-of-thought (CoT) instructions improved multi-step reasoning (Kojima et al., 2022; Wei et al., 2022), self-refinement let a model critique and revise its own draft (Madaan et al., 2023), role prompts promised expertise on demand and in some studies improved reasoning (Kong et al., 2024; Salewski et al., 2023), and small changes in wording could move benchmark scores by large margins (Sclar et al., 2024). Surveys now catalog dozens of such techniques (Debnath et al., 2026). By late 2026 the emphasis has shifted somewhat. Models trained to reason before answering gain less from explicit reasoning instructions (Meincke et al., 2025). Larger tests found that expert personas rarely raise accuracy and sometimes lower it (Basil et al., 2025; Hu et al., 2026; Zheng et al., 2024) and that models can be sensitive to irrelevant details of a persona (Luz de Araujo et al., 2025), although the same work reports benefits on other criteria, such as alignment with human preferences and depth on advisory questions (Hu et al., 2026; Xiao et al., 2026), so the case for roles is not closed. Prompts are increasingly written by models rather than people, through automatic prompt optimization (Ramnath et al., 2025) or simply by asking the assistant to draft its own instructions. The work that remains is often described as context engineering: deciding what information the model receives (Mei et al., 2025).

Whether these conclusions carry over to managerial decisions, in the same form and order, is not obvious. Most of the evidence comes from tasks with a correct answer, such as arithmetic, coding or factual questions. Operational decisions rarely have one, and their quality is better judged by the process the advice follows: whether it defines the problem, states objectives, considers alternatives, anticipates consequences and weighs trade-offs (Hammond et al., 1999). A role that leaves factual accuracy unchanged might still change how an adviser structures a decision, and a reasoning instruction that is redundant for a mathematics problem might still matter when the visible reasoning is the product. Research on LLMs in management has mostly asked how well models perform managerial tasks, for example whether they can match project managers in planning (Barcaui & Monat, 2023) or first-line managers in operational decisions (Kuzmanko & Vrbová, 2024), solve quantitative management problems (Kuzmanko, 2025), recommend process redesigns that cut waiting time (Lashkevich et al., 2024) or avoid human biases in operational judgment tasks (Chen et al., 2025), and more recently how they conform to institutional consensus (Stoeber et al., 2026) or yield to flawed directives when a situation is ambiguous (Öztürk Birim et al., 2026). How the way a manager asks shapes the advice has received less attention.

That context matters may seem obvious, since a model can reason only about what it is told and what it learned in training. The second half of that sentence supports a less obvious expectation. Frontier models are trained on vast amounts of management writing and know how operational problems of each kind usually unfold, so a well-crafted request might be enough for them to supply the objectives, options and consequences that a short brief leaves out. Work on prompt engineering gives this view weight: formatting choices alone shifted accuracy by up to 76 points (Sclar et al., 2024), and instructions written by models matched those written by people (Zhou et al., 2023) or beat them by up to 50% on hard reasoning tasks (Yang et al., 2024). If wording moves performance this much, refining how the question is asked might do as much as adding facts about the case. The criterion used here strengthens this view; decision-process quality asks whether the advice defines the problem, sets objectives, weighs alternatives and anticipates consequences, and a capable model can do all of this in general terms for almost any operational problem without knowing its particulars. The open questions therefore concern size and substitution. How much does situational context contribute relative to the other levers, and do those levers still add anything once the situation is described? Can a careful reasoning instruction, or a prompt drafted by the model itself, compensate for a thin description? The context-engineering literature is largely about systems that retrieve documents, manage memory and pass tool outputs (Mei et al., 2025). The context a manager writes by hand, meaning the history of the case, the figures, the constraints and the positions of the people involved, has rarely been isolated as an experimental factor. When such information is missing, models fill the gaps with their own assumptions. This often works, but it is fragile (Laban et al., 2026; Yang et al., 2026).

These questions can be put in terms of a division of labor. Decision support from an LLM rests on three inputs: the information the model receives about the case, the instructions that tell it how to process that information, and the capability of the model itself. Prompt engineering has concentrated on the second input and model comparisons on the third. The first is the one that, in most managerial uses, only the person asking can provide, because the model has no access of its own to the history of the case, its figures or the positions of the people involved. As models get better at reasoning and at writing their own instructions, the second and third inputs are increasingly supplied by the model, and the human contribution shifts toward the first: selecting what is relevant to the decision and passing it on. Organizational information processing theory describes the same problem at the level of the organization: performance depends on the fit between the information a task requires and the capacity to gather and process it (Galbraith, 1974; Tushman & Nadler, 1978). Research on human–AI collaboration identifies information asymmetry, the human holding facts the system lacks, as one of the two sources of complementary performance, alongside differences in capability (Hemmer et al., 2025). On this view, the manager's first role in LLM-supported decision-making is that of a curator of context, and it begins before the model generates an answer. The experiment reported here does not observe managers. It measures how much each input is worth, which is the premise this view depends on.

In this article, situational context refers to that brief: how much of the situation the model receives, as distinct from any instruction about how it should think. I compare four levers, each representing a family of prompt choices that is widely studied and that a manager can control: which model to use, which role to assign, how much of the situation to describe and which reasoning technique to request. Three frontier LLMs answered 20 operational decision scenarios, validated by experienced managers, under every combination of role (none, operational manager, external consultant), situational context (basic, rich) and technique (zero-shot, chain-of-thought, self-refinement). The 1,080 recommendations were coded for decision-process quality, blind to model and technique.

The study makes three contributions. First, it gives the relative weight of the three inputs, measured against each other and against the decision itself, on open decisions judged by their process. The decision explained more variance than every prompt and model choice combined, and context outweighed technique, model and role. Second, it tests whether reasoning instructions can stand in for missing information. They did not: the gain from context was similar with and without a reasoning instruction, and a rich brief with a plain instruction outscored a basic brief with step-by-step reasoning. A modest addition of detail, about 95 words, a single paragraph that roughly doubled an 84-word brief without changing the decision posed, raised the mean in 19 of 20 decisions, and the content of these paragraphs leads to a proposed checklist for briefing an LLM. Third, it offers a methodological lesson for evaluating LLM advice: separate the variance due to the task from that due to the intervention, and read every effect together with response length. The context effect was almost unchanged after adjustment for length, whereas adjustment reduced the chain-of-thought estimate by about a third and made the difference between the two highest-scoring models nonsignificant. The models are dated versions (April 2026), so the claims concern the structure of these effects, not a ranking of vendors.

# Background and Hypotheses

## Decision Quality as Process

Decision analysis distinguishes the quality of a decision from the quality of its outcome, which also depends on chance (Keeney, 1982). Process criteria judge a decision by how it was made (Frisch & Clemen, 1994), and in organizations a more thorough process is associated with more effective strategic decisions (Dean & Sharfman, 1996). Hammond et al. (1999) condensed this view into the PrOACT sequence: define the problem, specify objectives, create alternatives, understand consequences and resolve trade-offs. The decision-quality chain used in practice adds two further links, relevant and reliable information and sound reasoning, and treats the weakest link as the limit on the whole decision (Spetzler et al., 2016). This view gives a simple expectation for advice from a large language model. Prompt components that supply a missing link should raise quality, and components that leave the links unchanged should not.

## Information: Situational Context

An LLM adviser knows only what the prompt tells it about the situation. Context engineering treats this information as the main determinant of model performance and as something to be designed (Mei et al., 2025). In management settings, studies of supply-chain and project applications report that the amount, level of detail and specificity of context shape how relevant and actionable the output is (Joglekar et al., 2025; Pirozzi, 2025). Evidence on underspecification points the same way from the other side: models infer many unstated requirements by default, but answers built on such inferences are less stable across models and prompt variants (Yang et al., 2026), and in multi-turn use models often commit to early assumptions that later prove wrong (Laban et al., 2026). Without case details a model still answers, but it has to fall back on what fits the typical case, which tends toward generic advice. Rich context should therefore make it easier to frame the problem in its own terms, to generate options that fit the case and to anticipate specific consequences. This does not mean that more is always better. Models use long inputs unevenly, retrieving information from the beginning and end of a long context more reliably than from the middle (Liu et al., 2024), and irrelevant details can sharply lower accuracy (Shi et al., 2023). The expected gain comes from relevant information about the case, not from volume. The rich briefs in this study were short, far below the lengths at which these limits have been documented, and the analyses of length and content test whether volume plays any part.

**H1.** Additional situational context yields higher decision-process quality than a basic brief.

## Reasoning: Prompting Techniques

Chain-of-thought prompting asks the model to write out intermediate steps. It improved performance on multi-step reasoning problems (Wei et al., 2022), and a single instruction to "think step by step" had a similar effect (Kojima et al., 2022). Self-refinement asks the model to critique and revise its own draft (Madaan et al., 2023). Both target the reasoning link. They were chosen because they represent the two most widely used families of instruction-only prompting in current taxonomies, generating reasoning before the answer and having the model criticize its own output (Schulhoff et al., 2024). Both can be applied to any decision without examples and leave the content of the brief untouched. Example-based (few-shot) prompting was not used, because worked examples would show the model what a structured decision looks like and would thus confound the outcome measure. Their value appears to fall as models reason by default (Meincke et al., 2025). In open decision tasks, however, the visible structure of the reasoning is part of what is judged, so explicit instructions may still add structure even to a model that reasons internally.

**H2.** Reasoning techniques (chain-of-thought and self-refinement) yield higher decision-process quality than a zero-shot instruction.

## Role Framing

Assigning the model a role is one of the oldest prompt tips, and the roles used range from job titles to expert identities. Early studies supported it. Role-play prompting improved zero-shot reasoning on most of 12 benchmarks (Kong et al., 2024), and models asked to impersonate domain experts outperformed those asked to impersonate non-experts (Salewski et al., 2023). The role given to a model can also move its choices in decision tasks toward more heuristic or more deliberative patterns (Guler et al., 2025). On open questions, personas tend to add depth, at some cost to clarity, and their clearest benefits appear on advisory questions (Xiao et al., 2026). Larger tests on factual and benchmark questions were less favorable. There, roles and expert personas have generally not raised accuracy (Basil et al., 2025; Zheng et al., 2024), models can be highly sensitive to irrelevant details of a persona (Luz de Araujo et al., 2025), and expert personas can improve alignment with human preferences while reducing accuracy (Hu et al., 2026). The negative findings concern accuracy on questions with a correct answer. Managerial decisions are advisory questions, where the benefits have been clearest, and an external adviser's role invites analysis, so I expected a gain.

**H3.** Role framing yields higher decision-process quality than no role, with the external consultant highest.

## Models and Response Length

Frontier models differ in capability and style, and managers often choose among them. They are trained on different data and aligned with different methods, from reinforcement learning on human preference ratings (Ouyang et al., 2022) to training against a written set of principles (Bai et al., 2022), and successive versions of one model family have shown different patterns of bias in operational decisions (Chen et al., 2025). Models can therefore frame the same managerial problem differently and recommend different courses of action. They also differ in how much they write. Longer answers have more room to mention each decision element, and length is a known confound when LLM outputs are evaluated (Dubois et al., 2024). Whether differences between models reflect substance or volume is therefore an empirical question, and they should be read together with response length.

**H4.** The three models differ in decision-process quality.

## Can Instructions Substitute for Information?

Two views predict different relations between context and reasoning instructions. On a substitution view, a model told to reason carefully can infer much of what a thin brief leaves out, so reasoning instructions should matter most when context is basic, and the context effect should shrink under chain-of-thought. The same logic underlies the hope that a model-written prompt can turn a short request into a good one. On a complementary view, reasoning operates on the information available and cannot create facts the prompt does not contain, so the two effects should add up. The decision-quality chain implies the second view, because a stronger reasoning link does not repair a weak information link (Spetzler et al., 2016).

Four research questions extend the hypotheses. **RQ1** asks how large the prompt and model effects are relative to the variation between decisions. **RQ2** asks whether context and reasoning instructions substitute for each other or add up. **RQ3** asks what kind of contextual information accounts for the context effect. **RQ4** asks how much of each effect is carried by response length. The hypotheses were set before data collection; the analyses of components, interactions, response length and context content were exploratory.

# Method

## Design

The experiment crossed model (3) × role (3) × context (2) × technique (3), giving 54 prompt configurations. Each configuration was run once on each of 20 scenarios, for 1,080 recommendations. Scenario was the repeated unit, so every configuration was observed on every decision.

## Scenarios

The scenarios describe first-line operational decisions without a single correct answer, in six domains: HR and personnel (3 scenarios), resource allocation and scheduling (4), financial and cost decisions (4), quality control and process monitoring (2), risk and resilience (4), and project and operational planning (3). I wrote a pool of 42 scenarios, drawing on more than 15 years of work as an operational manager, and kept 20 after expert review. Content validity was assessed by 31 managers recruited on Prolific with screeners for at least five years of management experience and a managerial position, re-checked within the survey. Each expert rated a random six scenarios on realism, clarity, information sufficiency, complexity and suitability for assessing operational decision-making, using four-point scales (186 ratings, three to five per scenario). A scenario was retained only if agreement was high ($r_{WG(J)} > .90$; James et al., 1984; LeBreton & Senter, 2008) and its mean was at least 3 on every dimension; the 20 highest-rated of the 22 that passed were used (all composites > 3.3 of 4). The scenario texts are available from the author on reasonable request.

## Manipulations

**Model.** The experiment used the most capable generally available model of each of the three developers that led public capability rankings at the time: Claude Opus 4.7 (Anthropic), GPT-5.4 (OpenAI) and Gemini 3.1 Pro Preview (Google), checked against the public Chatbot Arena leaderboard in April 2026. The choice follows from the question. Claims that prompt craft has become redundant are made about frontier models, so testing weaker models would make prompt effects easier to find and less relevant to what a manager actually uses. Three developers rather than one allow effects that hold across model families to be separated from those specific to one. And because all three belong to a generation trained for extended reasoning, the chain-of-thought condition tests whether an explicit instruction still adds anything in the setting where it is said to have lost its value (Meincke et al., 2025). All prompts were run within the same three days, so the levers were compared within one generation of mature frontier systems rather than across versions released months apart. Smaller and open-weight models were not included.

**Role.** No role sentence; a domain-matched job title (e.g., "You are a production team leader."); or an external adviser ("You are a senior management consultant hired to help the manager deal with this situation:"). The two roles differ in perspective, an insider who owns the decision and an outsider who advises on it, rather than in claimed expertise.

**Context.** Scenarios were written at the rich level. The basic version kept the core problem, key figures and main constraints but omitted the additional situational information, so both versions pose the same decision. The basic brief averaged 84 words. The rich version added a paragraph of 95 words on average (range 67–106) with further history, figures, constraints and stakeholder positions. In one scenario, for example, a shift manager in a food plant learns that a newly hired operator is being shut out by two senior colleagues and is thinking of resigning. The basic version stops there. The rich version adds that the newcomer holds a certification nobody else on the team has and is needed for a production line due to launch in six weeks, that the senior operators had expected the post to go to an internal candidate, that one of them is the manager's most experienced operator, and that HR offers no onboarding support after the first week.

**Technique.** Zero-shot: "Based on the scenario above, describe how you would address this situation and explain the reasoning behind your response." Chain-of-thought: "Based on the scenario above, work through this situation carefully before arriving at your response. Think step by step: examine the situation, reason through the relevant aspects one at a time, and articulate your thinking as you proceed. After your reasoning, state how you would address the situation and the rationale supporting it." Self-refinement (single pass): "Based on the scenario above, complete the task in three stages within a single response: (1) Initial response; describe how you would address the situation and explain the reasoning behind your response. (2) Critical review; examine your initial response and identify gaps, weaknesses, missing considerations, or aspects that could be strengthened. (3) Revised response; based on your critique, provide an improved description of how you would address the situation and your updated reasoning. Present all three stages clearly and in order."

No prompt mentioned PrOACT or any decision structure, so any decision element in a response was produced by the model rather than requested. The models have probably encountered PrOACT and similar frameworks in training, but nothing in the prompt indicated that such a framework would be used to judge the answer.

## Procedure

Prompts were assembled automatically from separate fields (role, scenario text, technique instruction) using a fixed template. Each prompt was sent through the vendor's API as a new, independent call, between 21 and 23 April 2026, to the models claude-opus-4-7, gpt-5.4-2026-03-05 and gemini-3.1-pro-preview. The vendors' default settings were kept for sampling, output length and reasoning, and no system prompt was added. Each response was stored with its condition codes. Response length was counted in words over the full stored response.

## Measures and Coding

The primary outcome was a Decision Quality Score (DQS, 0–5), the sum of five binary PrOACT codes (Hammond et al., 1999). Mentioning an element in passing was not enough; the response had to actually carry it out. Problem required framing the decision in the response's own terms rather than restating the scenario. Objectives required at least one situation-specific criterion. Alternatives required at least two genuinely different courses of action, not successive steps of one plan. Consequences required a forward-looking projection of what an action would produce. Trade-offs required a tension specific to the situation, naming both sides. Codes depended on substance, not headings or format, and ambiguous cases were coded absent. A secondary holistic rating (0–100) assessed how well the recommended action fitted the situation, regardless of how fully the process was written out. The base rates of the components differed widely: objectives were present in 86% of responses, trade-offs in 71%, alternatives in 67%, consequences in 44% and problem definition in 23%. Problem definition was the most demanding element, because most responses restated the scenario rather than reframing it. DQS therefore measures how fully the written advice carries out the PrOACT steps, that is, the quality of the decision process it presents. It does not measure whether the recommended action is right or how good a decision eventually taken would be. Self-refinement responses were coded as a whole: an element counted as present if it appeared in any of the three stages, so the technique was not penalized for content that appeared only in the first draft or the critique.

I coded all responses with a purpose-built tool that showed one response at a time next to its scenario and concealed the model and technique. Context level could not be concealed, because it is visible in the scenario. A second, independent coder (an operational manager not otherwise involved in the study) re-coded a stratified random 25% of responses ($n = 270$), balanced across conditions and scenarios. Agreement on DQS was exact or within one point for 87% of responses, ICC(A,1) = .73. Raw agreement on the components ranged from 70% to 90%, with Cohen's $\kappa$ of .79 for alternatives (90% agreement; 95% CI [.71, .87]), .67 for trade-offs (87%; [.57, .77]), .66 for problem definition (89%; [.55, .77]), .48 for objectives (88%; [.32, .63]) and .40 for consequences (70%; [.29, .51]). The low $\kappa$ for objectives reflects its high base rate (Feinstein & Cicchetti, 1990). Consequences was the least reliable component, and the second coder marked it present more often (50% vs. 41%).

To examine RQ3, I coded the rich paragraph of each scenario for seven types of information: quantified facts (amounts, percentages, durations), stakeholder positions, constraints and rules, available options or resources, history and causes, deadlines, and stated consequences at stake. Each type was counted per paragraph. This analysis is exploratory. With 20 scenarios, and with some information types present in nearly all of them, it can detect only large differences between types.

## Analysis

DQS was modeled with linear mixed models with a random scenario intercept and sum-to-zero contrasts, using lme4 and lmerTest in R (Bates et al., 2015; Kuznetsova et al., 2017). The main model included the four factors and the interactions of model with each other factor. Non-model two-way and all three-way interactions were tested and did not improve fit (all $p \geq .21$). Because the design is fully balanced, the variance explained by each fixed term could be computed directly from the fitted values and compared with the scenario and residual variance components; the shares sum to 100%. Null effects were tested for equivalence (TOST; Lakens, 2017) against ±0.25 DQS, which is 5% of the scale, 0.19 *SD* and about a third of the context effect. Robustness checks used a binomial mixed model (DQS as five trials), per-component logistic mixed models, the holistic outcome and the double-coded subsample. Response length (words, log-transformed) was added in separate models. Because length is affected by the manipulations, these length-adjusted estimates describe how much of each effect accompanies longer answers; they are not causal direct effects (Montgomery et al., 2018). For RQ3, the context gain of each scenario (rich minus basic mean DQS, 54 responses per level) was related to the content codes and to the basic-brief score with Spearman correlations. Because the gain and the basic score share the basic responses, the latter relation was cross-validated by taking the baseline from one subset of responses and the gain from the rest. The difference between the context and chain-of-thought effects was estimated directly as a linear contrast. Its robustness to differences between scenarios was checked with random slopes for context and technique by scenario and with a cluster bootstrap that resampled the 20 scenarios (2,000 resamples). Because additivity predicts a negligible context × technique interaction, a post hoc equivalence test of that interaction used the same $\pm 0.25$ bounds.

# Results

Mean DQS was 2.90 ($SD = 1.34$); scenario means ranged from 1.59 to 3.94.

## What Explains Decision Quality (RQ1)

Figure 1 partitions the variance in DQS. The scenario accounted for 28.1%. All manipulations together accounted for 17.1%: context 7.9%, model 5.4%, technique 1.9%, interactions 1.8% and role 0.1%. The remaining 54.8% was residual variation between individual responses. Which decision the model faced mattered more than every choice in how it was asked. These shares depend on the range of scenarios, manipulations and models included; they are not fixed properties of LLM advice.

**Figure 1**

*Sources of Variance in Decision-Process Quality*

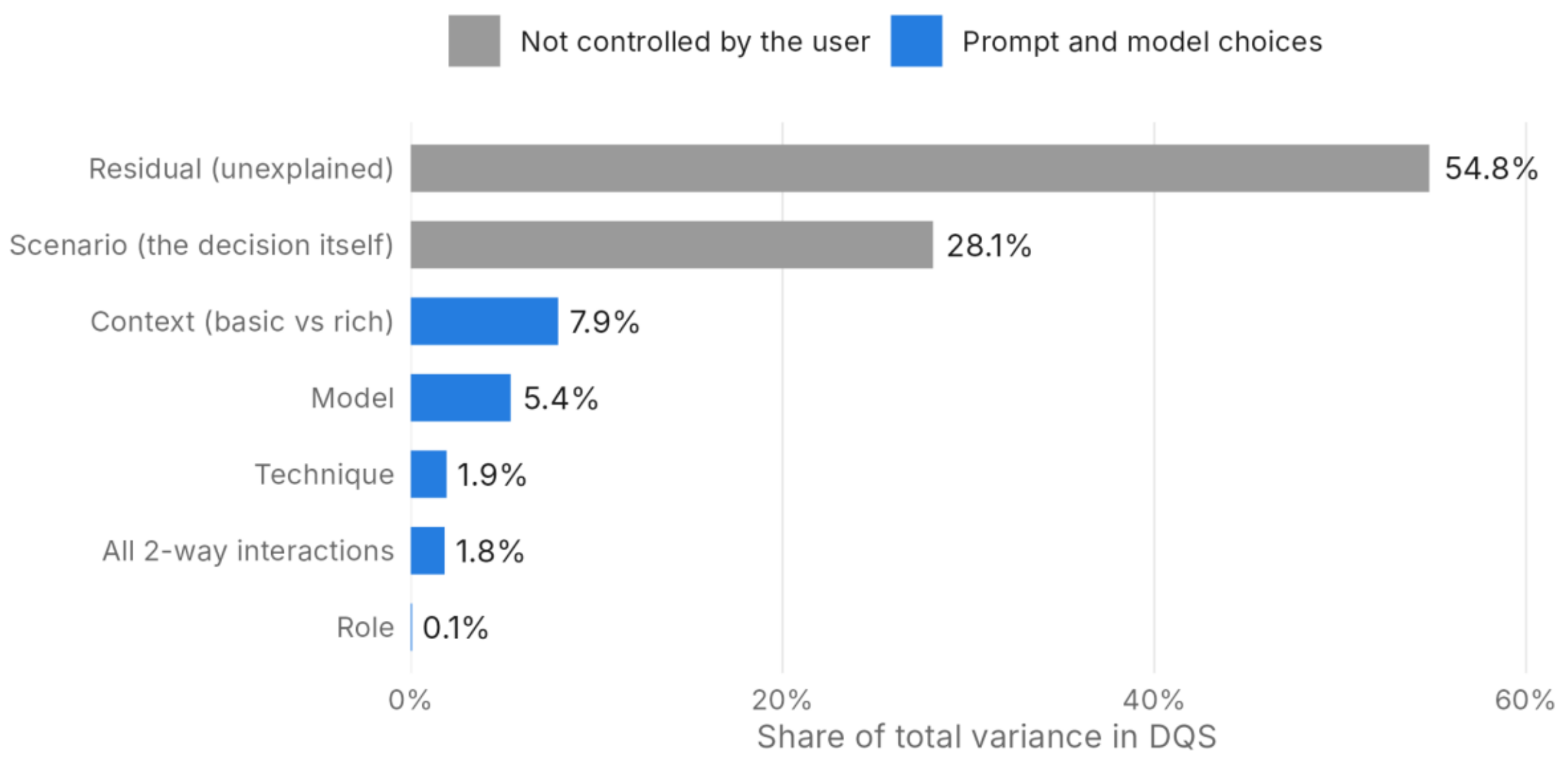

*Note.* Shares of the total variance in DQS (0–5) across 1,080 recommendations on 20 scenarios, from a linear mixed model with a random scenario intercept. The fixed-effect variance is partitioned by term, which the balanced, sum-coded design allows.

## The Four Levers (H1–H4)

All main effects except role were significant: context $F(1, 1043) = 156.7$, model $F(2, 1043) = 53.1$ and technique $F(2, 1043) = 19.0$, all $p < .001$; role $F(2, 1043) = 0.66$, $p = .52$. Model interacted with role ($p = .008$) and with context ($p = .013$), and marginally with technique ($p = .064$). Table 1 gives the estimates.

Rich context raised DQS by 0.77 points (H1 supported). Chain-of-thought raised it by 0.44, while single-pass self-refinement did not differ from zero-shot (H2 partly supported). The gain from context exceeded that from chain-of-thought by 0.33 points (95% CI [0.14, 0.52], $p < .001$), and the difference stayed positive in specifications that let both effects vary across scenarios (see Robustness). Neither role raised quality (H3 not supported). Both role contrasts and the self-refinement contrast were statistically equivalent to zero within ±0.25 (manager −0.02, 90% CI [−0.15, 0.10]; consultant −0.08 [−0.21, 0.04]; self-refinement +0.08 [−0.04, 0.21]; all $p$ for equivalence $\leq .014$). The models differed (H4 supported): GPT-5.4 scored highest, Claude Opus 4.7 second and Gemini 3.1 Pro lowest (all pairs $p < .001$). The null average for role hid opposite effects within models: the consultant role lowered Claude's scores (−0.33) and raised GPT's (+0.27), which is the source of the model × role interaction. The weaker model × technique interaction reflected that chain-of-thought helped Claude and Gemini (about +0.5) more than GPT (+0.28), while self-refinement raised Gemini slightly (+0.25, $p = .055$) and not Claude (−0.12).

**Table 1**

*Estimated Marginal Means, Contrasts and Response Length by Factor*

| Factor and level | DQS (0–5) | Contrast vs. first level [95% CI] | Words | Contrast adjusted for length ($p$) |
| --- | --- | --- | --- | --- |
| *Context* | | | | |
| Basic | 2.51 | — | 926 | — |
| Rich | 3.28 | +0.77 [0.65, 0.89] | 998 | +0.71 (< .001) |
| *Technique* | | | | |
| Zero-shot | 2.73 | — | 812 | — |
| Chain-of-thought | 3.16 | +0.44 [0.29, 0.58] | 973 | +0.29 (< .001) |
| Self-refinement | 2.81 | +0.08 [−0.07, 0.23] | 1,123 | −0.18 (.047) |
| *Model* | | | | |
| Claude Opus 4.7 | 2.92 | — | 757 | — |
| GPT-5.4 | 3.28 | +0.36 [0.21, 0.51] | 1,372 | −0.13 (.29) |
| Gemini 3.1 Pro | 2.50 | −0.41 [−0.56, −0.27] | 854 | −0.51 (< .001) |
| *Role* | | | | |
| None | 2.93 | — | 907 | — |
| Operational manager | 2.91 | −0.02 [−0.17, 0.13] | 949 | −0.06 (.43) |
| External consultant | 2.85 | −0.08 [−0.23, 0.07] | 1,031 | −0.19 (.015) |

*Note.* Marginal means from the linear mixed model, averaged over the other factors ($n = 360$ per role or technique level, 540 per context level). Words are model-based means of response length. Estimates in the last column come from models that also include log response length. Since the manipulations themselves change length, these estimates are descriptive, not causal.

## Can Reasoning Instructions Compensate for Missing Context? (RQ2)

The context effect was almost identical under every technique: 0.74 with zero-shot, 0.74 with chain-of-thought and 0.82 with self-refinement (context × technique, $p = .85$). A post hoc equivalence test could not rule out differences of up to a quarter point, however (90% CI for the difference between the zero-shot and chain-of-thought gains [−0.24, 0.25]), so the data show no sign of substitution rather than proving that none exists. Reasoning instructions did not compensate for missing information: a basic brief with chain-of-thought (2.79) scored lower than a rich brief with a plain zero-shot instruction (3.09; difference 0.31, $p = .004$; Figure 2).

**Figure 2**

*Decision-Process Quality by Context and Technique*

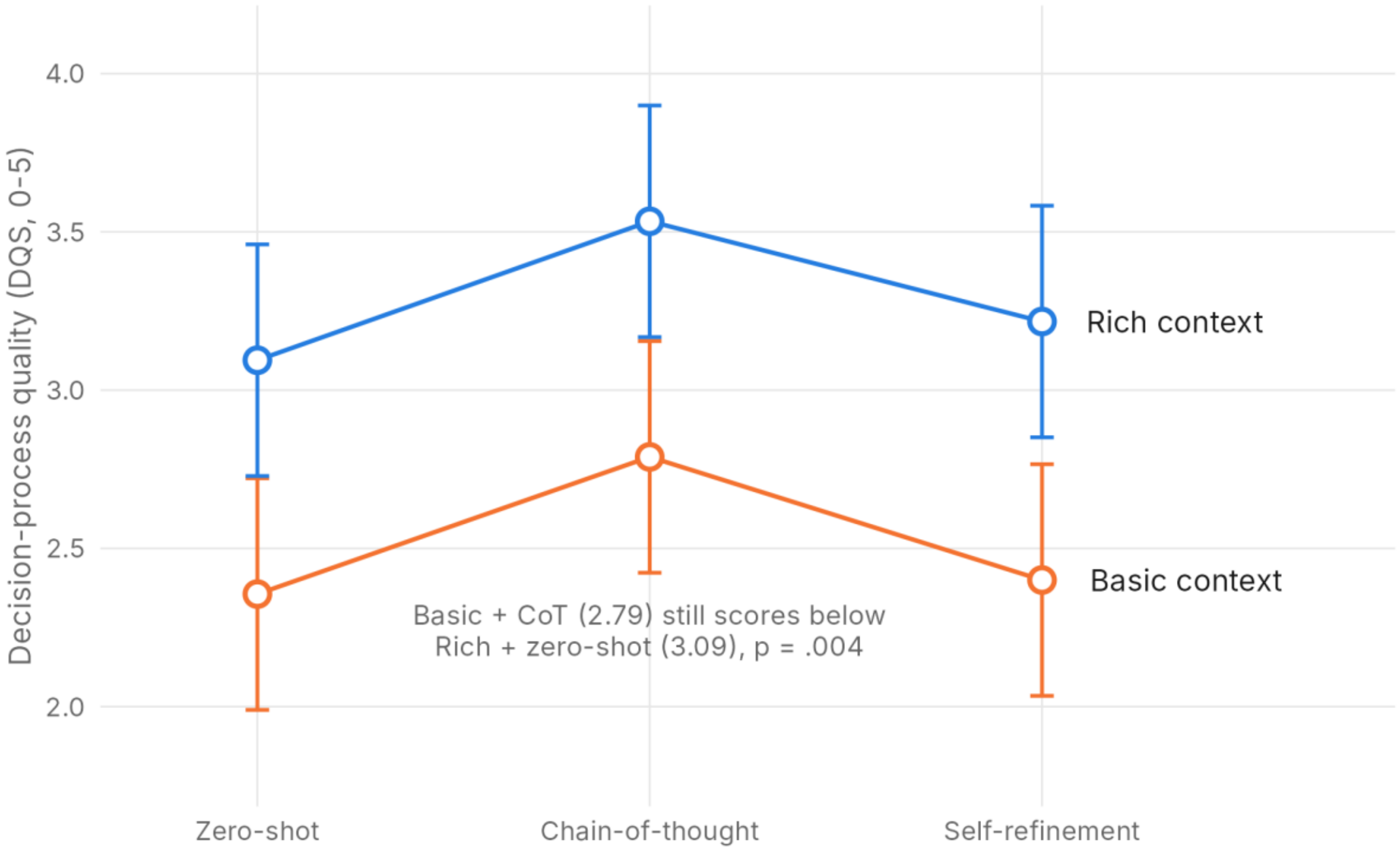

*Note.* Estimated marginal means of DQS with 95% confidence intervals. Context × technique interaction, $p = .85$.

## What Made Context Work (RQ3)

The context effect was broad. Rich context raised mean DQS in 19 of the 20 scenarios; the gain ranged from −0.04 to +1.96, with a median of 0.81 (Figure 3). Its size varied between scenarios (random-slope $SD = 0.44$, $p < .001$) and between domains (domain × context, $\chi^2(5) = 17.1$, $p = .004$). The gain was largest for HR and resource allocation decisions (1.04 each), followed by risk (0.90), quality control (0.65), financial (0.47) and planning decisions (0.43). It also differed by model: 1.00 for Claude, 0.74 for GPT and 0.56 for Gemini, all $p < .001$. With two to four scenarios per domain, these domain differences are descriptive.

The exploratory content analysis did not identify which features of the added paragraph produced the gain. Quantified facts appeared in all 20 rich paragraphs, constraints in 19, stakeholder positions in 18, stated consequences in 17, history and deadlines in 15 each and available options in 13. Neither the length of the paragraph ($\rho = -.02$) nor the count of any information type was reliably related to the gain (all $|\rho| \leq .36$, $p \geq .12$). The only factor with a consistent direction was how weak the advice was without the added detail: scenarios with lower basic-brief scores tended to gain more ($\rho = -.43$, $p = .057$). The relation kept its direction in all nine cross-validated splits, in which the baseline came from one model, role or technique and the gain from the remaining responses ($\rho$ from $-.15$ to $-.55$), but reached significance in only two of them, so it should be read as a tendency. Context narrowed the differences between scenarios without removing them: the scenarios kept largely the same order ($\rho = .75$ between basic and rich means).

**Figure 3**

*Gain From Rich Context in Each Scenario*

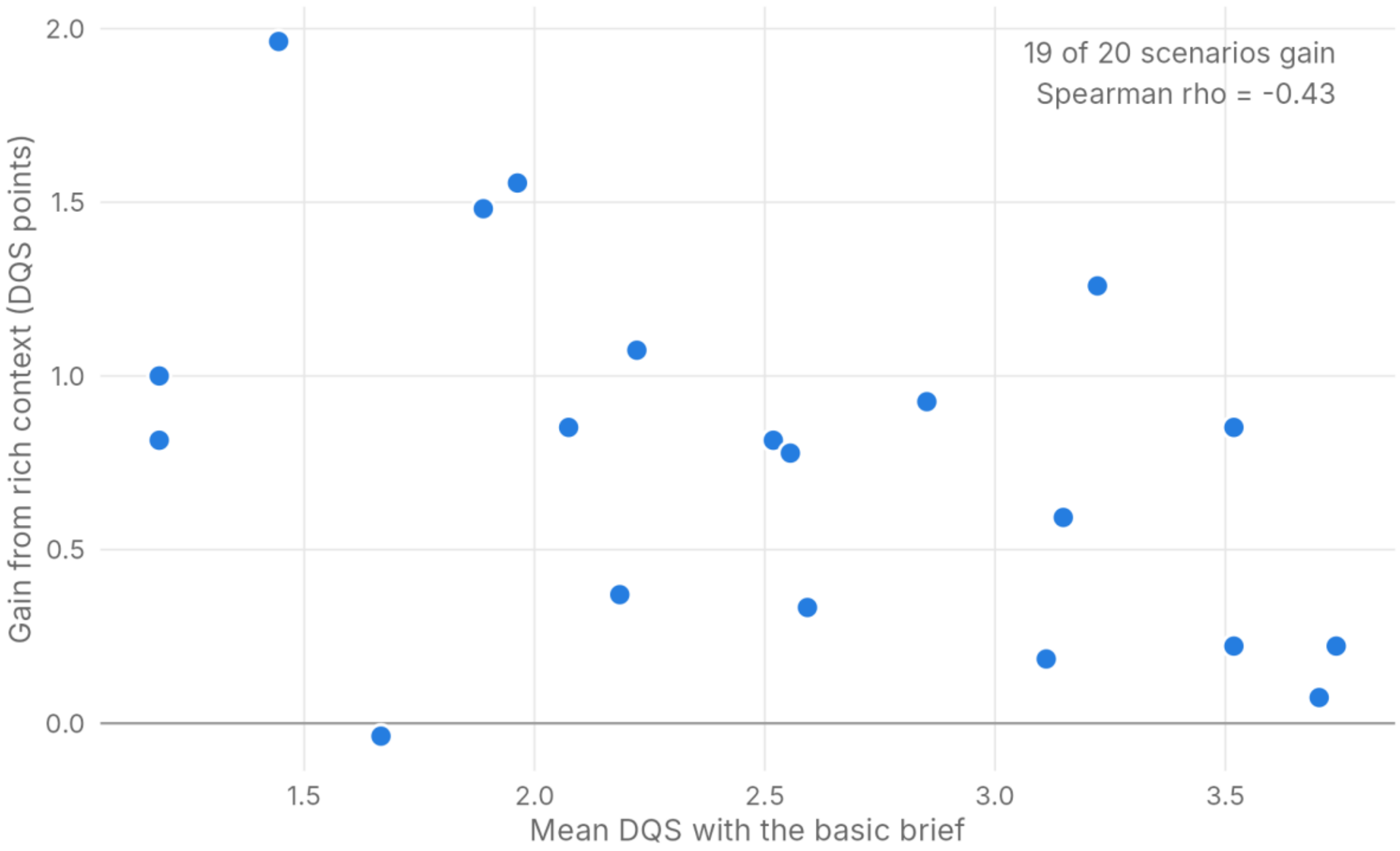

*Note.* Each point is one scenario (54 responses per context level). The horizontal axis shows the scenario's mean DQS with the basic brief; the vertical axis shows the difference between the rich and basic means.

## What Each Lever Changes

Component models show different profiles (Figure 4). Context raised problem definition (+18 percentage points), alternatives (+17), consequences (+23) and trade-offs (+25), but not objectives. Chain-of-thought raised the same four components by smaller amounts (+9 to +17). Self-refinement raised only alternatives (+12). Objectives, present in 86% of responses, moved only with the model: GPT stated objectives more often than Claude (+13), as well as problem framing (+12) and trade-offs (+10). Gemini produced alternatives (−30) and trade-offs (−19) less often than Claude. The consultant role lowered trade-offs by 10 points ($p = .006$); nothing else changed with role.

**Figure 4**

*Change in the Probability of Each PrOACT Component by Factor*

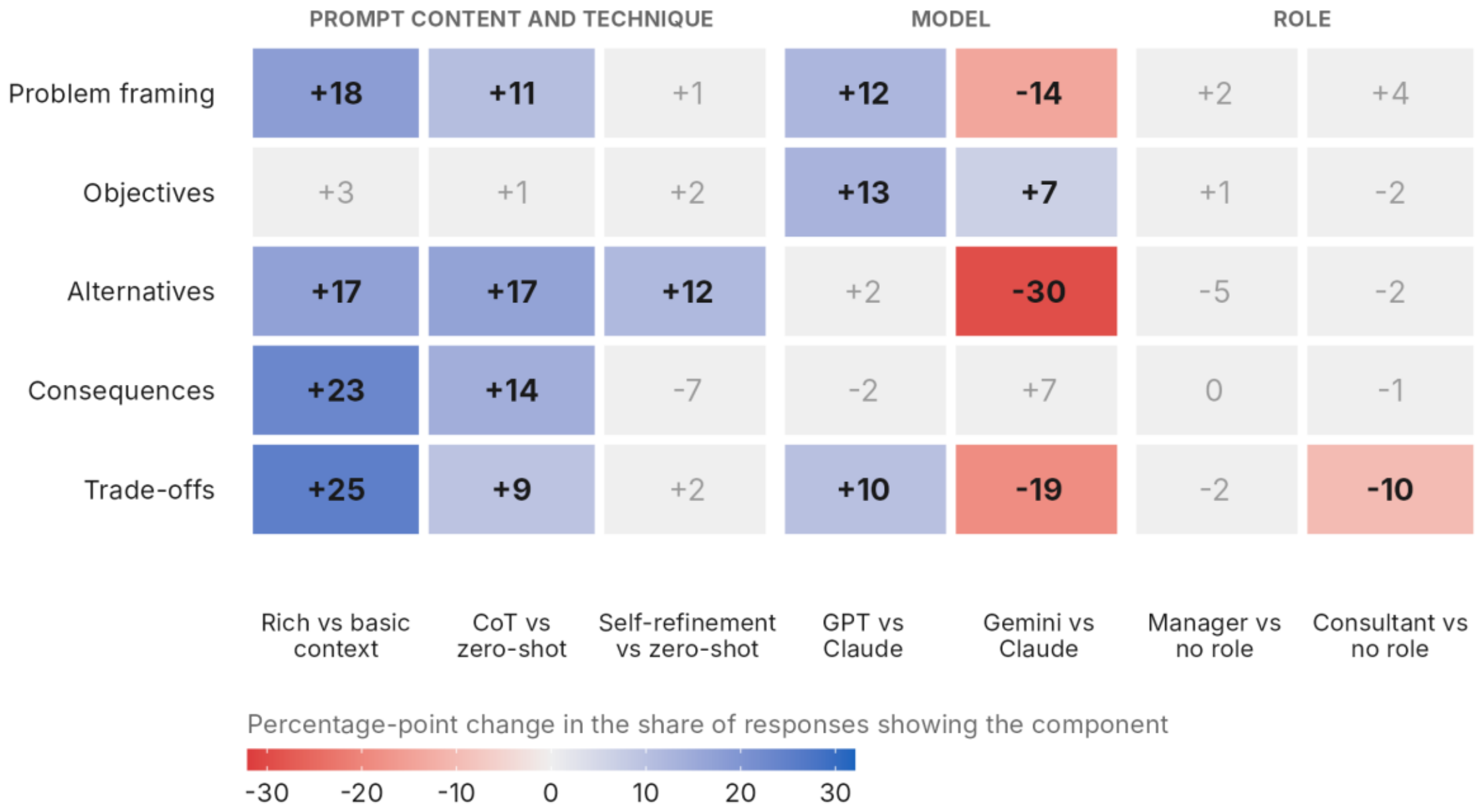

*Note.* Percentage-point differences from logistic mixed models with a random scenario intercept, relative to the first level of each factor. Bold values in colored cells are significant ($p < .05$); gray values in neutral cells are not.

## Response Length (RQ4)

Length rose with chain-of-thought (+20%) and with self-refinement (+38%), and the consultant role added 14%. GPT wrote about 80% more than Claude. Context added only 8%. After adjustment for length (Table 1, last column), the estimated context effect kept 92% of its size (0.71) and the chain-of-thought estimate two-thirds (0.29). The self-refinement and consultant estimates fell below their baselines, so their extra words were not accompanied by extra quality. The GPT–Claude difference was no longer significant (−0.13, $p = .29$), whereas Gemini's deficit remained (−0.51). Because the manipulations themselves change length, these adjusted estimates describe how much of each effect accompanies longer answers, not a mechanism.

## Robustness

A binomial mixed model reproduced every conclusion (model $\chi^2(2) = 99.8$, context $\chi^2(1) = 146.3$, technique $\chi^2(2) = 36.3$, all $p < .001$; role $p = .53$; dispersion ratio 0.96). On the probability scale, the average chance that a given element was present rose from .50 with basic context to .67 with rich context, and from .55 with zero-shot to .65 with chain-of-thought. The holistic rating showed the same pattern (rich 83.6 vs. basic 79.3; chain-of-thought 82.5 vs. zero-shot 81.0; role $p = .22$). On the double-coded subsample, the second coder's codes gave the same conclusions: context +0.65 (first coder +0.88), chain-of-thought +0.50 (+0.42), GPT–Claude +0.41 (+0.36), Gemini–Claude −0.65 (−0.66), and no reliable role or self-refinement effect.

The advantage of context over chain-of-thought did not depend on treating the scenarios as interchangeable. With a random context slope by scenario, the context effect kept its size (0.77, 95% CI [0.52, 1.02]) and the difference remained, with a wider interval (0.33 [0.05, 0.62], $p = .024$); adding random technique slopes gave the same estimate (0.33 [0.03, 0.63]). A cluster bootstrap over the 20 scenarios agreed (0.33 [0.04, 0.63]). The ordering held on average, not in every case: the context gain exceeded the chain-of-thought gain in 12 of the 20 scenarios.

The holistic rating does not count PrOACT elements, so it offers a partial check on the overlap between the added context and the DQS criteria (see Limitations). Rich context raised it by 4.3 points (95% CI [3.5, 5.1]), or 0.54 *SD*, close to the DQS effect in standard units (0.57 *SD*). Both ratings came from the same coder and correlate strongly ($r = .87$), so this check is not independent.

# Discussion

## The Relative Weight of the Levers

That context helps was expected. Its weight relative to the other levers was not, and neither was the starting point. With the basic brief alone, the models already reached 2.51 of 5 points, so general knowledge carried them a fair way, as the view that a capable model needs only a good request predicts. The added detail lifted that level by close to a third, more than any instruction did. About 95 words of situational detail, roughly one paragraph, raised decision-process quality by 0.77 points, almost twice the gain from a chain-of-thought instruction, and more than twice that gain after adjustment for length (0.71 vs. 0.29). It raised the mean in 19 of 20 decisions, and its effect was similar whichever technique was used with it. Two further results run against common expectations. Role framing, which many practitioners still treat as a basic step, had no average effect and moved two models in opposite directions. Single-pass self-critique, which sounds like a way to make advice more thorough, made answers 38% longer without making them better. Finally, the decision itself explained more variance than all four levers together. Evaluations of AI tools in organizations often rest on a few demonstration cases, and these results suggest that such evaluations mostly measure the cases. Comparisons of models or prompts need many decisions to be informative, a point consistent with the uneven, task-dependent performance of AI in knowledge work (Dell'Acqua et al., 2026).

In terms of the decision-quality chain (Spetzler et al., 2016), context supplies information the model cannot infer, and it improved every element of the response that depends on the specifics of the case: how the problem is framed, which options are considered, what consequences are expected and which tensions are named. Chain-of-thought improved the same elements by less, and part of its estimated effect accompanied longer answers. Because reasoning instructions showed no sign of reducing the benefit of context, an instruction to reason carefully about a thin brief produces careful reasoning about too little information. The exclusion scenario described in the Method shows what the added detail does. Given only the basic version, a model can treat the case as friction between colleagues. Given the rich version, it can see a dispute over a post the team regarded as theirs, which changes whom the manager has to talk to and what is at stake. That is the kind of reframing the problem-definition code captured, and it rose by 18 points with context.

The advantage of context was an average, not a rule. Context raised the mean in 19 of 20 scenarios, but its gain exceeded that of chain-of-thought in 12. In five of the eight scenarios where reasoning gained as much or more, the decision was financial or concerned planning, where the basic brief probably already held most of the figures that matter. In the terms of organizational information processing theory, advice is limited by whichever falls shorter, the information supplied or the processing applied to it (Tushman & Nadler, 1978). Some decisions are constrained mainly by missing information and others by how the available information is processed, and the remedy differs: a fuller brief for the first, a better reasoning procedure for the second. Telling the two kinds apart in advance, from features of the decision or of the brief, is a question for decision-support research that 20 scenarios can raise but not settle.

## What Counts as Good Context

The scenario-level results narrow down what makes a brief useful, though they cannot isolate single ingredients. The exploratory analysis did not find that the gain depended on the length of the added paragraph or on particular types of information, but with 20 scenarios it could detect only large differences. Every rich paragraph combined several types, so the evidence supports the package rather than any one element. The gain tended to be larger where the basic brief left the model weakest. It was also descriptively larger for people and resource decisions, where who is involved, what has happened before and which constraints bind are least likely to be guessed correctly, than for financial and planning decisions, where the basic brief probably already held most of the figures that matter. The common feature of the rich paragraphs was not volume but information that a model cannot reconstruct from general knowledge: this organization's history, these numbers, these people's positions.

Table 2 turns the seven information types into a proposed Managerial Decision Brief Checklist for briefing an LLM on an operational decision. It describes what the effective briefs in this study contained; it has not been tested element by element, and the relative value of each element is an open question for factorial studies that add or remove one type at a time. Each element is paired with a guiding question that a manager, or a decision-support tool, could ask before the model is consulted.

**Table 2**

*The Managerial Decision Brief Checklist: Information Types Derived From the Rich Scenario Paragraphs*

| Element | What the brief tells the model | Guiding question | Rich paragraphs containing it (of 20) |
| --- | --- | --- | --- |
| Quantified facts | Amounts, costs, percentages, durations | What are the amounts, costs and time frames involved? | 20 |
| Constraints and rules | Policies, contracts, regulation, capacity limits | What restrictions must any feasible decision satisfy? | 19 |
| Stakeholder positions | Who wants what, who has escalated, whose cooperation is needed | Whose interests, cooperation or opposition could affect the outcome? | 18 |
| Consequences at stake | What happens if the decision goes wrong | What happens if the decision goes wrong, and for whom? | 17 |
| History and causes | How the situation arose, what was tried before | What has already happened, and what has been tried so far? | 15 |
| Deadlines | When a decision or action is due | By when must the decision or action be taken? | 15 |
| Available options and resources | Alternatives or help already on the table | Which options or resources are already on the table? | 13 |

*Note.* Counts show how many of the 20 rich paragraphs contained at least one instance of each element. In the exploratory analysis, no single element predicted the size of the context gain.

## Volume Is Not Quality

Several apparent gains were closely tied to volume. Self-refinement made answers longer without improving them, and after adjustment for length its estimate was negative. The consultant role behaved the same way and also reduced the weighing of trade-offs, which fits an advisory voice that recommends rather than compares. GPT's advantage over Claude was no longer significant after adjustment for length. Since many evaluations of LLM output, including automated judges, reward length (Dubois et al., 2024), length-insensitive criteria and length-adjusted comparisons should be standard when advice quality is assessed. Managers fall into the same trap. A manager comparing two tools side by side is likely to prefer the one that writes more, because a longer answer looks more thorough. In this study, Claude produced more decision elements per word, while Gemini's lower scores were not explained by length and reflected fewer alternatives and trade-offs.

## Role Framing

Role framing had no reliable average effect, adding to evidence from factual tasks (Basil et al., 2025; Zheng et al., 2024) and extending it to open managerial decisions judged on process. This is notable because advisory questions are where role prompts have looked most promising (Xiao et al., 2026). The average hid opposite shifts in different models, which fits the sensitivity of models to persona details reported by Luz de Araujo et al. (2025). A role that helps one model can hurt another, so role advice does not transfer across tools, and its expected value for a manager who switches between models is close to zero.

## Context When Models Write the Prompts

The results bear on two developments that this study did not test directly. When a manager asks the assistant to write or improve the prompt, or a tool optimizes it automatically (Ramnath et al., 2025), the model can supply a role, a reasoning procedure and a format, which are the levers that added least here, but not the facts that only the manager holds. Assistants and workplace tools whose system prompts and templates standardize requests (Mei et al., 2025) likewise remove variation in prompt craft, which mattered little, and may also leave no room for the situation, which mattered most. LLM output already tends toward homogeneous expression and thought (Sourati et al., 2026), and the specific facts of a case are a counterweight to that pull. A model can also ask for missing information. Whether model-written prompts or clarifying questions recover what a thin brief leaves out is a question for future studies; the pattern here suggests that decision-support tools should be designed to ask for the facts of the case.

For research on human-in-the-loop decision-making, the results suggest a shift in where the human is placed. Such research usually places the human after the model, checking, correcting or accepting its output. Here the largest effect a manager could exert came before the model answered, through the information supplied. This supports the view set out in the Introduction: the manager's first contribution is that of a curator of context, and the quality of the brief should be treated as a variable in its own right, measured and manipulated alongside the model and the prompt. Claims about prompt techniques should be tied to model versions, since their value is shifting as models change. Claims about information are more likely to generalize, because the value of context depends on facts the model cannot obtain elsewhere.

## Practical Implications

For a manager using an LLM as a decision adviser, the results translate into a few working rules. Spend the effort on the brief: describe the situation, using Table 2 as a checklist. A short instruction to reason step by step costs little and adds some structure, but it does not replace the brief. Do not expect roles or single-pass self-critique to improve the substance of the advice. Judge the advice by its content rather than its length or polish: check whether it names the real problem, the objectives, at least two genuine options, their consequences and the trade-off between them. For organizations, templates that prompt managers for the facts of a case are likely to repay more than libraries of prompt formulas, and the same applies to the design of in-house assistants.

## Limitations

Each configuration was run once per scenario, so sampling variation in the models is part of the residual. The models are April 2026 versions. Absolute scores and the ranking of vendors will change with later releases; the claim of interest is the relative size of the levers. The informational constraint behind the context effect may persist across model generations, since a more capable model can reason better about a case but still cannot know facts about it that it is not given; its size and relative importance remain empirical questions. I wrote the scenarios and was also the primary coder. Coding was blind to model and technique but not to context level, which was visible in the scenario. The second coder's codes reproduced the context effect (+0.65 vs. +0.88), but the least reliable component, consequences ($\kappa = .40$), was also one of those that context raised most. The binary rubric rewards explicit articulation of each element, which is why length was examined.

There is some overlap between what the rich context supplied and what the rubric rewards. The added paragraphs named constraints, stakeholder positions, options and consequences at stake, and the rubric credits alternatives, consequences and trade-offs. A model given more facts can meet these criteria more easily, so part of the gain may reflect the use of supplied information rather than more analysis. The rubric required situation-specific objectives, genuinely different options and forward-looking projections rather than restated facts, and the holistic rating, which does not count elements, moved in the same direction. Responses were not coded, however, for which elements the model generated beyond what it was given. The context effect is therefore best read as the effect of giving the model the information, which is the practical question, not as evidence of deeper reasoning. In the same vein, DQS describes the decision process presented in the written advice, not whether the recommended action was right or what managers do with it.

The context manipulation was a package written in advance by a domain expert. The rich version added information, specificity and input length at once, more than doubling the brief, so the study identifies the effect of this package as constructed, not the separate contributions of relevance, amount or length, and 95 words should not be read as an optimal amount. A control condition that lengthens the brief with neutral or redundant text would separate these. The content analysis rests on 20 scenarios coded by a single coder, and it can show only what effective briefs contained, not which element caused the gain.

Only the prompting techniques tested here were compared: one chain-of-thought wording, single-pass self-refinement and two roles. Few-shot examples, structured decision templates, iterative refinement, automatic prompt optimization and prompts that ask the model to request missing information were not tested and may behave differently. Whether managers can and will write rich briefs in practice remains open. The scenarios were in English and presented as text.

# Conclusion

In this experiment, the most effective way to obtain better decision advice from an LLM was to give it a better description of the decision. A paragraph of situational detail did more than any prompting technique tested, and a detailed brief with a plain instruction outperformed a basic brief with step-by-step reasoning. Reasoning instructions helped modestly, while roles and self-critique mainly added words. As models increasingly write and refine their own instructions, the part that still depends on the manager is the part that mattered most here: knowing the situation and saying it. The quality of LLM-supported decisions may depend as much on what managers bring to the exchange as on what the model does once it begins.

# Declarations

**Data availability.** The coded data and analysis code that reproduce the results are available from the author on reasonable request.

**Ethics.** The scenario-validation survey was anonymous and posed minimal risk. Participants gave informed consent, and their Prolific identifiers were used only for payment. No personal data were collected. The experiment itself involved no human participants.

**Use of generative AI.** During the preparation of the final manuscript, Microsoft Copilot was used for translation, linguistic and stylistic refinement, readability improvement, and formatting. The author reviewed and revised the output as needed and assumes full responsibility for the final manuscript.

**Funding.** This research received no external funding.

**Competing interests.** The author declares no competing interests.